\documentclass[11pt]{article}
\usepackage[margin=1in]{geometry}

\usepackage[authoryear,longnamesfirst]{natbib}
\usepackage{amsmath,amssymb,amsthm,mathtools}
\usepackage{bm}
\usepackage{booktabs}
\usepackage{enumitem}
\usepackage{hyperref}
\hypersetup{hidelinks}

\newtheorem{proposition}{Proposition}
\newtheorem{theorem}{Theorem}
\newtheorem{corollary}{Corollary}

\newtheorem{lemma}{Lemma}

\newcommand{\R}{\mathbb{R}}

\title{Constrained Equal Awards and Losses Extremize All Schur-Convex Inequality Measures}

\author{Paavani Tewari\\
  \small Huron High School, Ann Arbor, MI, USA\\
  \small \href{mailto:paavani.tewari@gmail.com}{paavani.tewari@gmail.com}\\
  \small ORCID: \href{https://orcid.org/0009-0008-5453-3159}{0009-0008-5453-3159}
  \and
  Ambuj Tewari\\
  \small Department of Statistics, University of Michigan\\
  \small Ann Arbor, MI, USA\\
  \small \href{mailto:tewaria@umich.edu}{tewaria@umich.edu}\\
  \small ORCID: \href{https://orcid.org/0000-0001-6969-7844}{0000-0001-6969-7844}}
\date{}

\begin{document}
\maketitle

\begin{abstract}
In bankruptcy problems, the constrained equal awards and constrained equal losses rules are known to be extremal with respect to the Lorenz order, and previous work has established corresponding extremality results for specific inequality measures such as the gap and the variance. This note shows that these results are instances of a single principle: Lorenz extremality implies extremality for every symmetric Schur-convex inequality measure. As corollaries, we obtain results not only for gap and variance but also for several related inequality measures. The note also records simple sufficient conditions, notably symmetry plus convexity, for verifying that newly proposed inequality measures are symmetric Schur-convex.
\end{abstract}

\noindent\textbf{Keywords:} Bankruptcy problems; Lorenz order; majorization; Schur-convexity.

\section{Introduction}

In the literature on bankruptcy problems~(see, for example, \citet{thomson2003axiomatic,thomson2019divide}), the constrained equal awards (CEA) and constrained equal losses (CEL) rules have been characterized in terms of the Lorenz order. In addition, several specific results show that these rules extremize familiar inequality measures such as the max--min gap and variance. The purpose of this short communication is to make explicit a simple unifying principle that appears to have remained implicit in this literature: once Lorenz extremality is known, extremality for a broad class of inequality measures follows immediately.

More precisely, we show that Lorenz-maximal vectors minimize, and Lorenz-minimal vectors maximize, every symmetric Schur-convex inequality measure over the feasible set. Existing gap and variance theorems are therefore special cases of a single general principle. The resulting formulation is useful not only conceptually, but also operationally: future inequality measures can be handled by checking Schur-convexity, often by a simple convexity argument.

We contribute a conceptual link between the bankruptcy literature and the classical Hardy-Littlewood-P\'olya theory of majorization~\citep{hardy1952inequalities,marshall2011inequalities}. We do not claim novelty for the underlying mathematics. Rather, our contribution is to identify a general principle that subsumes several known results and provides a reusable criterion for future ones.

\section{Lorenz extremality and the Hardy--Littlewood--P\'olya characterization}

Our main result is obtained by combining two classical ingredients.
The first comes from the theory of bankruptcy rules: the constrained equal awards
and constrained equal losses rules are extremal with respect to the Lorenz order.
The second comes from majorization theory: on fixed-sum domains, the Lorenz order
coincides with the partial order induced by all symmetric Schur-convex functions.

\subsection{Lorenz order and bankruptcy rules}

We begin by recalling the Lorenz order. For $x,y \in \R^N$, let
$x_{[1]} \le \cdots \le x_{[N]}$ and $y_{[1]} \le \cdots \le y_{[N]}$
denote their components arranged in increasing order. Suppose that
$\sum_{i=1}^N x_i = \sum_{i=1}^N y_i$. We say that $x$ \emph{Lorenz-dominates}
$y$, written $x \succeq_L y$, if
\[
\sum_{i=1}^k x_{[i]} \ge \sum_{i=1}^k y_{[i]}
\qquad \text{for all } k=1,\dots,N.
\]
Equivalently, $x$ is more equal than $y$ in the sense of the Lorenz order.

A useful intuition is provided by Pigou--Dalton transfers: if one vector can be
obtained from another by a sequence of sum-preserving transfers from larger to
smaller components, then the resulting vector Lorenz-dominates the original vector.
Thus, Lorenz dominance formalizes the idea that inequality is reduced by
transferring resources from those with more to those with less, while keeping the
total fixed.

We now turn to bankruptcy problems. Given claims $c \in \R_+^N$ and estate
$E \le \sum_{i=1}^N c_i$, let
\[
S = \left\{ x \in \R_+^N : \sum_{i=1}^N x_i = E,\; 0 \le x_i \le c_i \right\}
\]
be the feasible set of awards. The constrained equal awards (CEA) rule selects
the allocation that equalizes awards as much as possible subject to feasibility,
whereas the constrained equal losses (CEL) rule equalizes losses as much as
possible.

The following result is standard in the bankruptcy literature.

\begin{proposition}[CEA is Lorenz-maximal]
\label{prop:lorenz}
Let $S$ be the feasible set of awards vectors for a bankruptcy problem. Then
the CEA allocation is Lorenz-maximal in $S$.
\end{proposition}

By duality, the vector of losses induced by the CEL rule is Lorenz-maximal; see, for example, \citet[Section 13.1]{thomson2019divide}. These results establish CEA and CEL as extremal with respect to the Lorenz order. What they do not yet say is whether they are also extremal for broader classes of inequality measures.

\subsection{Hardy--Littlewood--P\'olya characterization}

We now recall the second ingredient, a classical characterization from
majorization theory. A symmetric function
$\Phi:\R^N\to\R$ is called \emph{Schur-convex} if it preserves the
majorization order. On fixed-sum domains, after translating between the
decreasing-order convention used for majorization and the increasing-order
convention used for the Lorenz order, this means
\[
x \succeq_L y
\;\Longrightarrow\;
\Phi(x)\le\Phi(y).
\]
The following proposition states the converse.

\begin{proposition}[Hardy--Littlewood--Pólya characterization]
\label{prop:hlp}
Let $S\subseteq\R^N$ be a set of vectors with common sum. Then, for any
$x,y\in S$,
$x \succeq_L y$ holds if and only if
$\Phi(x)\le\Phi(y)$
for every symmetric Schur-convex function $\Phi$.
\end{proposition}

This proposition is a reformulation, in the Lorenz-order language used in the
bankruptcy literature, of the classical Hardy--Littlewood--P\'olya
characterization of majorization; see
\citet[Section~4B]{marshall2011inequalities} and
\citet{hardy1952inequalities}. These references formulate the result in terms
of majorization, which orders coordinates decreasingly rather than
increasingly. On fixed-sum domains, the two conventions define the same
partial order.

\section{Main result}

We can now combine Propositions~\ref{prop:lorenz} and
\ref{prop:hlp}.

\begin{theorem}[CEA minimizes all Schur-convex functions]
\label{thm:main}
Let $S$ be the feasible set of awards vectors for a bankruptcy problem.
Then the CEA allocation minimizes every symmetric Schur-convex function
on~$S$.
\end{theorem}

\begin{proof}
By Proposition~\ref{prop:lorenz}, the CEA allocation is Lorenz-maximal
in~$S$. Proposition~\ref{prop:hlp} states precisely that a Lorenz-maximal vector minimizes every symmetric Schur-convex function. The conclusion follows immediately.
\end{proof}

By duality, the vector of losses induced by the constrained equal losses
rule is Lorenz-maximal. Therefore, the same argument shows that the CEL
rule minimizes every symmetric Schur-convex measure of inequality
applied to losses. Thus, the Lorenz-order perspective and the
Schur-convexity perspective lead to the same conclusion: once Lorenz
extremality is established, extremality for all symmetric
Schur-convex inequality measures follows immediately.

\section{Conditions implying Schur-convexity}

The previous section reduces the problem of proving new inequality results
to verifying that a candidate inequality measure is symmetric and
Schur-convex. The following classical sufficient conditions from
majorization theory make this verification straightforward in many
cases.

The following standard sufficient condition is classical; see
\citet[Chapter~3, Section~C, Proposition~C.2]{marshall2011inequalities}.

\begin{lemma}
If $\Phi:\R^N\to\R$ is symmetric and convex, then $\Phi$ is Schur-convex.
\end{lemma}

The following special case appears as Proposition~C.1 of
\citet[Chapter~3, Section~C]{marshall2011inequalities}.

\begin{corollary}
Any inequality measure of the separable form:
\[
\Phi(x)=\sum_{i=1}^N\varphi(x_i),
\]
where $\varphi:\R\to\R$ is convex, is Schur-convex.
\end{corollary}

These criteria immediately cover many familiar inequality measures.

\subsection{Examples of Schur-convex inequality measures}

A useful unified family of dispersion measures is
\[
D_p(x):=\min_{c\in\mathbb{R}} \sum_{i=1}^N |x_i-c|^p,\qquad 1\le p<\infty,
\]
together with
\[
D_\infty(x):=\min_{c\in\mathbb{R}} \max_i |x_i-c|.
\]
For each fixed $c$, the objective is symmetric and convex, hence Schur-convex. Thus, if $x \succeq_L y$, then for every $c$,
\[
\sum_{i=1}^N |x_i-c|^p \le \sum_{i=1}^N |y_i-c|^p.
\]
Taking the minimum over $c$ on both sides yields $D_p(x) \le D_p(y)$. Thus each $D_p$ is monotone with respect to the Lorenz order and is therefore Schur-convex by definition.
 
The cases $p=2$ and $p=\infty$ recover variance and the gap (up to normalization), respectively, while $p=1$ yields median absolute deviation. In the bankruptcy literature, the corresponding extremality results for variance (Theorems 13.13, 13.15) and the gap (Theorems 13.12, 13.14) are proved separately for the CEA rule, with the corresponding CEL results obtained by duality (see \citet[Section 13.5]{thomson2019divide}; see also Propositions~3 and 4 in \citet{schummer1997two} and Theorem~3 in \citet{thomson2003axiomatic}); here they follow immediately from the same general principle.

Another standard example is the entropy-type functional
\[
\Phi(x)=\sum_{i=1}^N x_i \log x_i,
\]
which is of separable convex form on $\mathbb{R}_+^N$, hence Schur-convex.

\subsection{Beyond convexity}

Convexity provides only a sufficient condition for Schur-convexity.
A more general verification tool is the classical
Schur--Ostrowski criterion
\citep[Chapter~3, Section~A]{marshall2011inequalities}.

If $\Phi$ is symmetric and continuously differentiable, then
$\Phi$ is Schur-convex whenever

\[
(x_i-x_j)
\left(
\frac{\partial\Phi}{\partial x_i}
-
\frac{\partial\Phi}{\partial x_j}
\right)
\ge0
\qquad
\text{for all }i,j.
\]

This criterion is useful when convexity is unavailable or difficult to
verify.

\subsection{Application to a normalized inequality measure}

As a final illustration, consider a normalized standard deviation of the form
\[
\mathrm{NSD}(x)=\frac{\mathrm{SD}(x)}{M(\bar x)},
\]
where $M(\bar x)$ denotes the maximum attainable standard deviation at the
same mean under the relevant bounds. On any fixed-sum feasible set,
$\bar x$ is constant, and hence so is $M(\bar x)$. Therefore,
$\mathrm{NSD}$ is simply a positive scalar multiple of $\mathrm{SD}$ on
that feasible set. Since the square root is increasing, the standard deviation induces the same ordering as the variance (equivalently, the $D_2$ dispersion measure), and is therefore Schur-convex. Hence, on the fixed-sum feasible set, $\mathrm{NSD}$ is Schur-convex.

This example illustrates how the general principle can be applied to new
inequality measures. Once Schur-convexity has been established, extremality
under the CEA rule follows immediately from Theorem~\ref{thm:main}, and
the corresponding statement for the CEL rule follows by duality.

\section{Discussion}

We identified the Hardy–Littlewood–P\'olya characterization as the missing conceptual link between two strands of the bankruptcy literature. On the one hand, classical results establish the Lorenz extremality of the constrained equal awards and constrained equal losses rules. On the other hand, existing work proves extremality results for individual inequality measures, such as the gap and the variance, by separate arguments. The present note shows that these results are instances of a single general principle: Lorenz extremality implies extremality for every symmetric Schur-convex inequality measure.

More broadly, this perspective converts future inequality results into routine
corollaries. Rather than proving extremality separately for each new measure,
it suffices to verify that the measure is Schur-convex. The verification tools
reviewed here, such as symmetry and convexity or the Schur--Ostrowski
criterion, then make the main theorem immediately applicable.

\section*{Acknowledgments}

% Optional.
The authors thank Michael A. Jones for introducing them to the mathematics of bankruptcy problems.

\bibliographystyle{plainnat}
\bibliography{refs}

\end{document}